\documentclass[aps,prb,letterpaper,amsmath,amssymb,superscriptaddress,footinbib,onecolumn,showkeys]{revtex4}

\usepackage{graphicx}
\usepackage{xcolor}
\usepackage{hyperref}

\usepackage{amsmath}
\usepackage{amssymb}
\usepackage{mathrsfs}

\usepackage[percent]{overpic}
\usepackage{tabularx}
\usepackage{multirow}

\usepackage{CJKutf8}
\usepackage{fix-cm}
\usepackage{orcidlink}

\makeatletter
\def\bibfont{\fontsize{9}{9.8}\selectfont\@clubpenalty\clubpenalty}
\makeatother

\hypersetup{
    colorlinks=true,
    linkcolor=magenta,
    citecolor=magenta,
    anchorcolor=green,
    urlcolor=magenta,
    pdfauthor={Xiao Wang and Jianda Wu}
}

\begin{document}
\begin{CJK*}{UTF8}{gbsn}

\title{Spin dynamics of the decaying $E_8$ particles}

\author{Xiao Wang (王骁)~\orcidlink{0000-0003-2898-3355}}
\affiliation{Department of Physics, Cornell University,
Ithaca, NY, USA}

\author{Jianda Wu (吴建达)~\orcidlink{0000-0002-3571-3348}}
\email[Author to whom any correspondence should be addressed. ]{wujd@tongji.edu.cn}
\affiliation{School of Physics Science and Engineering,
Tongji University, Shanghai 200092, P. R. China}


\begin{abstract}
The magnetic perturbation of $(1+1)$-dimensional Ising criticality produces eight stable $E_8$ particles.
Here we study their decay under a thermal perturbation using form-factor perturbation theory and the truncated conformal space approach.
The third and fourth mesons approach the two-particle threshold with quadratically vanishing binding energies.
The third-meson pole loses weight in the dynamical structure factor and disappears at the threshold.
For the fourth meson, a continuum resonance coexists with the bound-state pole and survives after the pole disappears.
These results establish how meson decay redistributes spectral weight in the $E_8$ spectrum and provide a route to identifying decaying mesons in quasi-one-dimensional Ising magnets.
\end{abstract}

\maketitle

\section{Introduction}

The $E_8$ particle spectrum emerges when a weak longitudinal field is applied to the critical transverse-field Ising chain.
It consists of eight massive excitations with universal mass ratios~\cite{Zamolodchikov1989} and provides a test bed for quantum criticality in quasi-one-dimensional magnets~\cite{WangReview2021,YangReview2023}.
Neutron and terahertz spectroscopy have identified these particles in BaCo$_2$V$_2$O$_8$ (BCVO)~\cite{Zhang2020,Zou2021}, and the dispersions of the three lightest particles have been measured~\cite{WangSpin2024}.
Reaching this regime requires locating the critical transverse field of the underlying one-dimensional system.
In BCVO, three-dimensional magnetic order from interchain coupling masks this critical point~\cite{Zou2021}; nevertheless, the ordering regime supplies the weak longitudinal field needed to access $E_8$ physics at the hidden one-dimensional quantum critical point.
This motivates studying how the $E_8$ particles decay away from the critical field.

Transverse-field detuning introduces the thermal perturbation of Ising field theory, which breaks $E_8$ integrability and opens decay channels above the multiparticle thresholds~\cite{DelfinoMussardoSimonetti1996,DelfinoGrinzaMussardo2006}.
On the ordered side, the longitudinal field confines domain walls into mesons~\cite{McCoyWu1978,Rutkevich2005,Rutkevich2008}.
The $E_8$ spectrum belongs to a continuous family of meson spectra governed by the relative strengths of the thermal and magnetic perturbations~\cite{FonsecaZamolodchikov2006,Zamolodchikov2013,Litvinov2025}.
Moreover, the lightest-meson mass and the crossings with the lowest two-particle threshold follow a common scaling across field-theory and lattice realizations~\cite{WangMesons2026}.
Related studies of Ising ladders also trace the evolution of meson masses and spectral weights~\cite{GaoMesons2025}.
At the $E_8$ point, exact form factors determine the single-particle and continuum contributions to the dynamical structure factor (DSF)~\cite{DelfinoMussardo1995,DelfinoSimonetti1996,Wang2021}.
Following these contributions away from the $E_8$ point reveals how mesons lose stability and merge into the continuum.
These studies identify the $E_8$ spectrum and the decay channels that open under thermal and magnetic perturbations.
How these channels manifest in the DSF away from the $E_8$ point, however, remains less explored.

In this paper, we study the decay of the $E_8$ particles in thermally perturbed Ising field theory.
We first use form-factor perturbation theory to determine their coupling to the two-particle continuum and the resulting shifts of the meson masses and decay thresholds.
We then compute the DSF and show that the third-meson pole loses weight as it approaches the two-particle threshold and merges into the continuum.
For the fourth meson, a resonance remains in the continuum as the bound-state pole weakens and disappears.
Finally, we use the truncated conformal space approach (TCSA) to reproduce the loss of meson weight and the enhancement of neighboring two-particle contributions.

\section{Ising field theory}
\label{sec:model}

Near its quantum critical point, the transverse-field Ising chain is described by the $c=1/2$ Ising conformal field theory.
The transverse-field detuning couples to the energy-density field $\varepsilon(x)$, while a longitudinal field couples to the spin field $\sigma(x)$, giving
\begin{equation}
H_f=H_{c=1/2}-\lambda\int dx\,\varepsilon(x)-h\int dx\,\sigma(x),
\label{eq:ift}
\end{equation}
where $\lambda$ and $h>0$ are the thermal and magnetic couplings, respectively.
The fields have scaling dimensions $1$ and $1/8$ and short-distance normalizations $\langle\varepsilon(x)\varepsilon(0)\rangle\sim|x|^{-2}$ and $\langle\sigma(x)\sigma(0)\rangle\sim|x|^{-1/4}$.
The dimensionless thermal coupling is $\eta_f=-\lambda/|h|^{8/15}$.
We set the velocity and $\hbar$ to unity.
In the numerical results, we set $h=1$ and normalize all plotted energies by $m_{1,f}(0)$.

At $\eta_f=0$, the Hamiltonian reduces to $H_{E_8}=H_{c=1/2}-h\int dx\,\sigma(x)$ and supports eight stable particles with masses $m_{a,f}(0)$, $a=1,\ldots,8$~\cite{Zamolodchikov1989}.
The lightest mass is $m_{1,f}(0)=C_f|h|^{8/15}$, where $C_f=4.40490857$, and the next three masses satisfy
\begin{equation}
\begin{aligned}
&m_{2,f}(0)=2m_{1,f}(0)\cos\frac{\pi}{5},\\
&m_{3,f}(0)=2m_{1,f}(0)\cos\frac{\pi}{30},\\
&m_{4,f}(0)=4m_{1,f}(0)\cos\frac{\pi}{5}\cos\frac{7\pi}{30}.
\end{aligned}
\label{eq:e8-mass-ratios}
\end{equation}
The third particle lies just below the lowest two-particle threshold $2m_{1,f}(0)$, whereas the fourth lies above it.
Away from this point, the Hamiltonian becomes
\begin{equation}
H_f=H_{E_8}+\eta_f|h|^{8/15}\int dx\,\varepsilon(x).
\label{eq:e8-perturbation}
\end{equation}
The thermal perturbation shifts the masses and couples the particles to the multiparticle continuum, allowing particles above threshold to decay.
A meson below the moving threshold $2m_{1,f}(\eta_f)$ is stable.

\section{Meson stability and decay}

The $E_8$ form factors determine the mass shifts and couplings induced by the thermal perturbation.
An asymptotic state $|A(\theta_1),\ldots,A(\theta_n)\rangle_{a_1,\ldots,a_n}$ is specified by the particle species $a_j=1,\ldots,8$ and rapidities $\theta_j$.
A one-particle state has energy $m_{a,f}(0)\cosh\theta$ and momentum $m_{a,f}(0)\sinh\theta$, with normalization
\begin{equation}
{}_{a}\langle A(\theta)|A(\theta')\rangle_b
=2\pi\delta_{ab}\delta(\theta-\theta').
\label{eq:e8-state-normalization}
\end{equation}
The energy-density form factors
\begin{equation}
F^{\varepsilon}_{a_1,\ldots,a_n}(\theta_1,\ldots,\theta_n)
=\langle0|\varepsilon(0)|A(\theta_1),\ldots,A(\theta_n)\rangle_{a_1,\ldots,a_n}.
\label{eq:e8-form-factor}
\end{equation}
Here $|0\rangle$ is the $E_8$ vacuum, and the form factors are evaluated at $\eta_f=0$ with the conventions of Refs.~\cite{Wang2021,Wang2024,Wang2025}.
Crossing then gives matrix elements between excited states, including disconnected contractions when the states share a particle.

The crossed two-particle form factor gives the first-order mass shift~\cite{DelfinoMussardoSimonetti1996},
\begin{equation}
 m_{a,f}(\eta_f)
 =m_{a,f}(0)+|h|^{8/15}\alpha_a\eta_f
 +O\!\left(|h|^{8/15}\eta_f^2\right),
 \label{eq:first-mass}
\end{equation}
where $\alpha_a=F^\varepsilon_{a,a}(i\pi,0)/m_{a,f}(0)$.
For the first four particles, $\alpha_1=-8.13701$, $\alpha_2=-7.01133$, $\alpha_3=-12.27275$, and $\alpha_4=-9.32636$.
The lightest mass therefore sets the moving two-particle threshold,
\begin{equation}
 2m_{1,f}(\eta_f)
 \simeq 2m_{1,f}(0)+2|h|^{8/15}\alpha_1\eta_f.
 \label{eq:moving-threshold}
\end{equation}

\begin{figure}[t]
 \centering
 \includegraphics[width=0.8\linewidth]{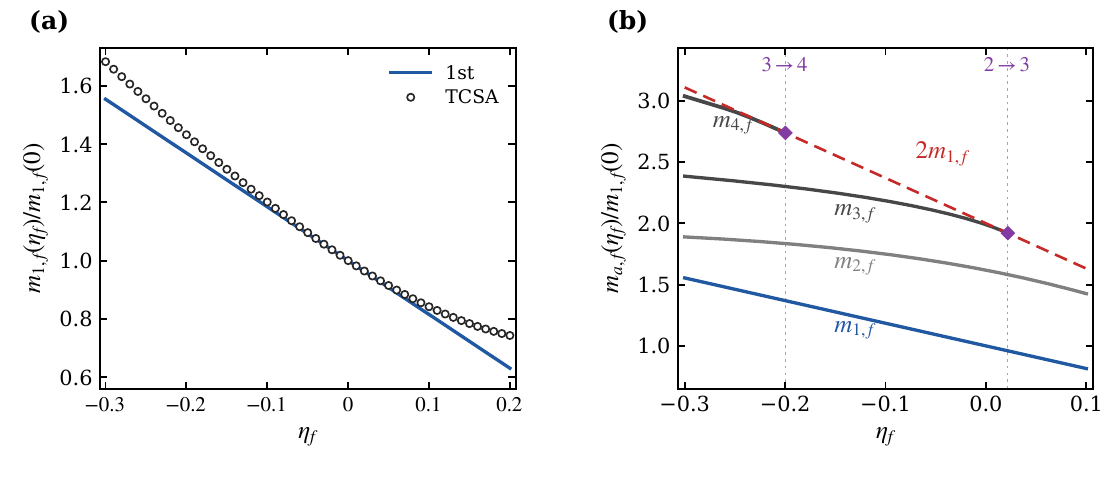}
 \caption{Meson masses and the two-particle threshold.
 (a) The lightest mass from first-order perturbation theory (solid line) and the TCSA result (circles).
 (b) The lightest mass and the three subthreshold branches of the projected Hamiltonian, with the two-particle threshold $2m_{1,f}$ (red dashed line).
 Diamonds mark the $2\to3$ and $3\to4$ crossings at $\eta_f\simeq0.02181$ and $-0.19964$.
 All energies are divided by $m_{1,f}(0)$.}
 \label{fig:1}
\end{figure}

On a circle of length $L$, let $E_n(L)$ and $P_n$ denote the unperturbed excitation energy and momentum of the unit-normalized state $|n\rangle_L$, with $E_0(L)=0$.
Fig.~\ref{fig:1}(a) compares the lightest mass from Eq.~\eqref{eq:first-mass} with TCSA results at $L=2\pi$ and conformal cutoff $30.125$.
Over $|\eta_f|\leq0.1$, the maximum deviation from TCSA is $3.2\%$ at first order.
The first-order mass remains within $6\%$ of TCSA in the spectral windows $-0.01\leq\eta_f\leq0.035$ and $-0.2475\leq\eta_f\leq-0.18$.

The thermal perturbation also mixes single particles with the $A_1A_1$ continuum.
This mixing and pair scattering are determined by the three- and four-particle form factors, which follow from the $E_8$ bootstrap~\cite{DelfinoMussardo1995,DelfinoSimonetti1996}.
The scattering matrix $S_{ab}$, residue equations, clustering, and operator normalization fix these form factors.
In particular, the annihilation-pole condition reads
\begin{equation}
\begin{aligned}
-i\mathop{\rm Res}_{\theta'=\theta+i\pi}
F^{\varepsilon}_{a,a,a_1,\ldots,a_n}
(\theta',\theta,\theta_1,\ldots,\theta_n)
={}&\left[1-\prod_{j=1}^{n}S_{a,a_j}(\theta-\theta_j)\right]
\times F^{\varepsilon}_{a_1,\ldots,a_n}
(\theta_1,\ldots,\theta_n).
\end{aligned}
\label{eq:ff-annihilation}
\end{equation}
The bound-state residue satisfies
\begin{equation}
\begin{aligned}
-i\mathop{\rm Res}_{\theta_a-\theta_b=iu_{ab}^{c}}
F^{\varepsilon}_{a,b,a_1,\ldots,a_n}
(\theta_a,\theta_b,\theta_1,\ldots,\theta_n)
={}&\Gamma_{ab}^{c}
F^{\varepsilon}_{c,a_1,\ldots,a_n}
(\theta_c,\theta_1,\ldots,\theta_n),
\end{aligned}
\label{eq:ff-bound-residue}
\end{equation}
where $u_{ab}^{c}$ is the fusion angle, $(\Gamma_{ab}^{c})^2=-i\mathop{\rm Res}_{\theta=iu_{ab}^{c}}S_{ab}(\theta)$, and energy and momentum conservation fix $\theta_c$.

These form factors give the projected Hamiltonian $H$ on $A_2$, $A_3$, $A_4$, and the pair states $|A(\theta),A(-\theta)\rangle_{1,1}$ with $\theta>0$.
We measure the energies of $H$ relative to the vacuum.
The reduced basis has unit normalization for a one-particle state and $2\pi\delta(\theta-\theta')$ normalization for a pair state, with integration measure $d\theta/(2\pi)$.
The projected Hamiltonian, self-energy, and response formulas use $h=1$.
For $a,b\in\{2,3,4\}$, the matrix elements follow
\begin{equation}
\begin{aligned}
&H_{a,b}(\eta_f)=m_{a,f}(0)\delta_{ab}
+\eta_f\frac{F^{\varepsilon}_{a,b}(i\pi,0)}
{\sqrt{m_{a,f}(0)m_{b,f}(0)}},~H_{a,11}(\theta\mid\eta_f)=
\eta_f\frac{F^{\varepsilon}_{a,1,1}(i\pi,\theta,-\theta)}
{\sqrt{m_{a,f}(0)m_{1,f}(0)\cosh\theta}},\\
&H_{11,11}(\theta,\theta'\mid\eta_f)
={}2\pi\delta(\theta-\theta')
\left[2m_{1,f}(0)\cosh\theta
+\frac{2\eta_f F^{\varepsilon}_{1,1}(i\pi,0)}
{m_{1,f}(0)\cosh\theta}\right]
\\
&~~~~~~~~~~~~~~~+\eta_f\frac{
F^{\varepsilon}_{1,1,1,1}
(-\theta+i\pi,\theta+i\pi,\theta',-\theta')}
{m_{1,f}(0)\sqrt{\cosh\theta\cosh\theta'}}.
\end{aligned}
\label{eq:ham-onemixcontinuum}
\end{equation}
Here the rapidities label the fixed $E_8$ momenta $p=m_{1,f}(0)\sinh\theta$.
The diagonal term shifts each $A_1$ energy to first order, so the continuum edge follows $2m_{1,f}(\eta_f)$ in Eq.~\eqref{eq:moving-threshold}.
The annihilation-pole condition fixes the diagonal four-particle matrix element,
\begin{equation}
\begin{aligned}
\lim_{\theta'\to\theta}
F^{\varepsilon}_{1,1,1,1}
(-\theta+i\pi,\theta+i\pi,\theta',-\theta')
={}&F^{\varepsilon,\mathrm{s}}_{1,1,1,1}(\theta,-\theta)
-4\varphi_{11}(2\theta)F^{\varepsilon}_{1,1}(i\pi,0),
\end{aligned}
\label{eq:paired-limit}
\end{equation}
where $F^{\varepsilon,\mathrm{s}}_{1,1,1,1}$ is the symmetric diagonal limit~\cite{PozsgayTakacs2008I,PozsgayTakacs2008II} and $\varphi_{11}(\theta)=-i\,d\log S_{11}(\theta)/d\theta$.
This limit cancels the annihilation poles before rapidity integration.
Diagonalizing this first-order Hamiltonian resums repeated particle--pair transitions and continuum scattering.

This coupling gives $A_4$ a decay width above the $A_1A_1$ threshold~\cite{DelfinoGrinzaMussardo2006}.
To second order, the $A_1A_1$ channel contributes the one-particle self-energy
\begin{equation}
\Sigma_{aa}^{(2)}(\omega)
=\eta_f^2\int_0^{\infty}\frac{d\theta}{2\pi}\,
\frac{\left|F^{\varepsilon}_{a,1,1}(i\pi,\theta,-\theta)\right|^2}
{m_{a,f}(0)m_{1,f}(0)\cosh\theta}
\frac{1}{\omega-2m_{1,f}(0)\cosh\theta+i0}.
\label{eq:dsf-second-selfenergy}
\end{equation}
Its imaginary part gives the leading $A_4$ decay width,
\begin{equation}
\Gamma_{4,f}
=\eta_f^2
\frac{\left|F^{\varepsilon}_{4,1,1}(i\pi,\theta_*,-\theta_*)\right|^2}
{m_{4,f}(0)^2m_{1,f}(0)\sinh\theta_*}
+O(\eta_f^3).
\label{eq:dsf-decay-width}
\end{equation}
Here the on-shell rapidity satisfies $m_{4,f}(0)=2m_{1,f}(0)\cosh\theta_*$.
The principal-value part shifts the resonance energy.

Below the continuum, the isolated eigenvalues (with zero momentum) of $H$ give the stable meson masses $m_{2,f}$, $m_{3,f}$, and $m_{4,f}$ shown in Fig.~\ref{fig:1}(b).
The lightest mass follows Eq.~\eqref{eq:first-mass}.
As $\eta_f$ increases, the fourth and third branches reach the threshold at $\eta_f\simeq-0.19964$ and $0.02181$, respectively.
Both branches lose binding quadratically as they approach the threshold,
\begin{equation}
 2m_{1,f}(\eta_f)-m_{a,f}(\eta_f)
 \propto (\eta_f-\eta_c)^2,
 \label{eq:threshold-binding}
\end{equation}
where $a=3,4$ and $\eta_c$ is the corresponding threshold coupling.
Furthermore, the TCSA gaps show the same sequence of threshold crossings.
The third and fourth gaps equal twice the first gap at $\eta_f\simeq0.02174$ and $-0.16150$, respectively, for $L=2\pi$ and $12\,820$ conformal states.
The third-meson crossing obtained from TCSA is close to the form-factor value, whereas the fourth-meson crossing occurs at a less negative coupling in TCSA.

\section{Dynamical signatures of particle decay}

The meson poles and decay resonances appear in the connected energy-density DSF,
\begin{equation}
D^{\varepsilon\varepsilon}(\omega,q)
=\int_{-\infty}^{\infty}dt\int_{-\infty}^{\infty}dx\,
 e^{i\omega t-iqx}
 \left[\langle\varepsilon(x,t)\varepsilon(0,0)\rangle_f
 -\langle\varepsilon\rangle_f^2\right].
\label{eq:dsf-definition}
\end{equation}
Here $\langle\cdot\rangle_f$ denotes the expectation value in the ground state of $H_f$.
At zero momentum the spectral representation follows
\begin{equation}
D^{\varepsilon\varepsilon}(\omega,0)
=\lim_{L\to\infty}2\pi L
\sum_{\substack{n\ne0\\P_{n,f}=0}}
\left|{}_L\langle n_f|\varepsilon(0)|0_f\rangle_L\right|^2
\delta\!\left(\omega-E_{n,f}+E_{0,f}\right).
\label{eq:dsf-lehmann}
\end{equation}
Thermal detuning also changes the transition matrix elements.
For a nondegenerate finite-volume level, the first-order matrix element
\begin{equation}
\begin{aligned}
{}_L\langle n_f|\varepsilon(0)|0_f\rangle_L
={}&{}_L\langle n|\varepsilon(0)|0\rangle_L
+\eta_f L\sum_{\substack{m\ne n\\P_m=0}}
\frac{{}_L\langle n|\varepsilon(0)|m\rangle_L
{}_L\langle m|\varepsilon(0)|0\rangle_L}{E_n(L)-E_m(L)}
\\
&-\eta_f L\sum_{\substack{m\ne0\\P_m=0}}
\frac{{}_L\langle n|\varepsilon(0)|m\rangle_L
{}_L\langle m|\varepsilon(0)|0\rangle_L}{E_m(L)}
+O(\eta_f^2).
\end{aligned}
\label{eq:dsf-general-perturbation}
\end{equation}
The two sums correct the excited state and the vacuum, respectively.
Near degeneracies, the eigenstates of $H$ resolve the mixing between one-particle and pair states.

At the $E_8$ point, Eq.~\eqref{eq:dsf-lehmann} reduces to
\begin{equation}
\begin{split}
\left.D^{\varepsilon\varepsilon}(\omega,0)\right|_{\eta_f=0}
={}&\sum_{n=1}^{\infty}\sum_{\{a_i\}}
\frac{1}{\prod_{a=1}^{8}N_a!}
\int_{-\infty}^{\infty}
\frac{d\theta_1\cdots d\theta_n}{(2\pi)^{n-2}}
\left|F^{\varepsilon}_{a_1,\ldots,a_n}
(\theta_1,\ldots,\theta_n)\right|^2
\\
&\times\delta\!\left(\omega-\sum_{i=1}^{n}
m_{a_i,f}(0)\cosh\theta_i\right)
\delta\!\left(\sum_{i=1}^{n}m_{a_i,f}(0)\sinh\theta_i\right).
\end{split}
\label{eq:dsf-e8-expansion}
\end{equation}
Here $\{a_i\}$ runs over the multisets of particle species, and $N_a$ counts particles of species $a$ in each multiset.
Single particles contribute delta-function peaks,
\begin{equation}
\left.D^{\varepsilon\varepsilon}_{a}(\omega,0)\right|_{\eta_f=0}
=\frac{2\pi|F^{\varepsilon}_{a}(0)|^2}{m_{a,f}(0)}
\delta\!\left(\omega-m_{a,f}(0)\right).
\label{eq:dsf-e8-pole}
\end{equation}
The $A_1A_1$ continuum comes from pairs with opposite rapidities,
\begin{equation}
\begin{split}
\left.D^{\varepsilon\varepsilon}_{11}(\omega,0)\right|_{\eta_f=0}
={}&\int_0^{\infty}d\theta\,
\frac{\left|F^{\varepsilon}_{1,1}(\theta,-\theta)\right|^2}
{m_{1,f}(0)\cosh\theta}
\delta\!\left(\omega-2m_{1,f}(0)\cosh\theta\right)
\\
={}&\left.
\frac{2\left|F^{\varepsilon}_{1,1}(\theta,-\theta)\right|^2}
{\omega\sqrt{\omega^2-4m_{1,f}(0)^2}}
\right|_{\theta=\operatorname{arcosh}[\omega/(2m_{1,f}(0))]}
\Theta\!\left(\omega-2m_{1,f}(0)\right).
\end{split}
\label{eq:dsf-e8-continuum}
\end{equation}
Here $\Theta$ is the Heaviside function, and the integration over $\theta>0$ counts each identical pair once.
The continuum line shape follows from the two-particle form factor,
\begin{equation}
\begin{aligned}
F^{\varepsilon}_{1,1}(\theta_1,\theta_2)
={}&\langle\varepsilon\rangle
[\alpha_{11}+\beta_{11}\cosh(\theta_1-\theta_2)]
\left[-i\sinh\frac{\theta_1-\theta_2}{2}\right]
\times\prod_{\gamma\in\{2/3,2/5,1/15\}}
\frac{G_\gamma(\theta_1-\theta_2)}
{P_\gamma(\theta_1-\theta_2)},
\end{aligned}
\label{eq:ff11}
\end{equation}
where $\alpha_{11}=-87.90247670$, $\beta_{11}=-70.00917205$, and $\langle\varepsilon\rangle=2.00314$.
The functions $P_\gamma$ and $G_\gamma$ are
\begin{equation}
\begin{aligned}
&P_\gamma(\theta)=
\frac{\cos(\pi\gamma)-\cosh\theta}{2\cos^2(\pi\gamma/2)},~G_\gamma(\theta)=
\exp\left[
2\int_0^\infty\frac{dt}{t}
\frac{\cosh[(\gamma-1/2)t]}{\cosh(t/2)\sinh t}
\sin^2\frac{(i\pi-\theta)t}{2\pi}
\right].
\label{eq:ff-minimal-factor}    
\end{aligned}
\end{equation}
The zero of $F^{\varepsilon}_{1,1}(\theta,-\theta)$ at $\theta=0$ gives a square-root continuum onset, so the spectral maximum lies above $2m_{1,f}(0)$.

The perturbed vacuum enters through the source components $J_n(\eta_f)=\sqrt{L}\,{}_L\langle n|[\varepsilon(0)-\langle\varepsilon\rangle_f]|0_f\rangle_L$ in the $E_8$ excited-state basis.
To first order in the projected space, the one-particle components follow
\begin{equation}
\begin{aligned}
J_a(\eta_f)={}&\frac{1}{\sqrt{m_{a,f}(0)}}
\Bigg[F^{\varepsilon}_{a}(0)^*
-\eta_f\sum_{b=2}^{4}
\frac{F^{\varepsilon}_{a,b}(i\pi,0)F^{\varepsilon}_{b}(0)^*}
{m_{b,f}(0)^2}\\
&~~-\eta_f\int_0^\infty\frac{d\theta}{2\pi}
\frac{F^{\varepsilon}_{a,1,1}(i\pi,\theta,-\theta)
F^{\varepsilon}_{1,1}(\theta,-\theta)^*}
{2m_{1,f}(0)^2\cosh^2\theta}\Bigg].
\end{aligned}
\label{eq:source-one}
\end{equation}
The pair component is given by
\begin{equation}
\begin{aligned}
J_{11}(\theta\mid\eta_f)
={}&\frac{1}{\sqrt{m_{1,f}(0)\cosh\theta}}
\Bigg[F^{\varepsilon}_{1,1}(\theta,-\theta)^*
-\eta_f\sum_{a=2}^{4}
\frac{F^{\varepsilon}_{a,1,1}(i\pi,\theta,-\theta)^*
F^{\varepsilon}_{a}(0)^*}{m_{a,f}(0)^2}
\\
&-\eta_f\frac{F^{\varepsilon}_{1,1}(i\pi,0)
F^{\varepsilon}_{1,1}(\theta,-\theta)^*}
{m_{1,f}(0)^2\cosh^2\theta}
\\
&-\eta_f\int_0^\infty\frac{d\theta'}{2\pi}
\frac{F^{\varepsilon}_{1,1,1,1}
(-\theta+i\pi,\theta+i\pi,\theta',-\theta')
F^{\varepsilon}_{1,1}(\theta',-\theta')^*}
{2m_{1,f}(0)^2\cosh^2\theta'}\Bigg].
\end{aligned}
\label{eq:source-pair}
\end{equation}
The term proportional to $F^{\varepsilon}_{1,1}(i\pi,0)$ comes from the one-particle terms in the two-particle diagonal matrix element.

The normalized eigenvectors $U_{\mu\nu}(\eta_f)$ of $H$ have excitation energies $E_{\nu,f}(\eta_f)$, with $\mu$ labeling the one-particle and pair basis states.
Their overlap with the source gives the transition amplitude,
\begin{equation}
J_{\nu,f}
=\sum_{a=2}^{4}U_{a\nu}^{*}(\eta_f)J_a(\eta_f)
+\int_0^{\infty}\frac{d\theta}{2\pi}\,
U_{11,\nu}^{*}(\theta\mid\eta_f)J_{11}(\theta\mid\eta_f).
\label{eq:dsf-dressed-amplitude}
\end{equation}
The one-particle and pair amplitudes add coherently, so their interference shapes the continuum line profile.
The resulting response is
\begin{equation}
D^{\varepsilon\varepsilon}(\omega,0)
=-2\operatorname{Im}
\sum_{\mu,\mu'}J_{\mu}^{*}(\eta_f)
\left[(\omega+i0)-H\right]^{-1}_{\mu\mu'}
J_{\mu'}(\eta_f).
\label{eq:dsf-projected-resolvent}
\end{equation}
The discrete eigenstates give the meson poles, while the scattering states contain the decay resonances.
The scattering states have asymptotic pair rapidity $\theta$ and dispersion
\begin{equation}
E_{11,f}(\theta)
=2m_{1,f}(0)\cosh\theta
+\frac{2\eta_f F^{\varepsilon}_{1,1}(i\pi,0)}
{m_{1,f}(0)\cosh\theta}.
\label{eq:dsf-pair-dispersion}
\end{equation}
Its lower edge is $E_{11,f}(0)=2m_{1,f}(\eta_f)$ to first order.
For scattering states normalized to $2\pi\delta(\theta-\theta')$, Eq.~\eqref{eq:dsf-dressed-amplitude} defines the amplitude $J_{\theta,f}$ and gives the continuum response,
\begin{equation}
\begin{split}
D^{\varepsilon\varepsilon}_{11}(\omega,0)
&=\int_0^{\infty}d\theta\,
|J_{\theta,f}|^2\delta\!\left(\omega-E_{11,f}(\theta)\right)
\\
&=\left.
\frac{|J_{\theta,f}|^2}
{2\sinh\theta\left[
 m_{1,f}(0)-\eta_f F^{\varepsilon}_{1,1}(i\pi,0)/
 \bigl(m_{1,f}(0)\cosh^2\theta\bigr)\right]}
\right|_{E_{11,f}(\theta)=\omega}
\Theta\!\left(\omega-2m_{1,f}(\eta_f)\right).
\end{split}
\label{eq:dsf-moving-continuum}
\end{equation}
The spectra in Fig.~\ref{fig:2} are convolved with a Gaussian of width $\sigma=0.015$, giving
\begin{equation}
D^{\varepsilon\varepsilon}_{\sigma}(\omega,0)
=2\pi\sum_{\nu}|J_{\nu,f}|^2
\frac{\exp[-(\omega-E_{\nu,f})^2/(2\sigma^2)]}
{\sqrt{2\pi}\sigma}.
\label{eq:dsf-broadened}
\end{equation}
The sum includes the bound states and the discretized continuum.
An isolated pole therefore has height
\begin{equation}
D^{\varepsilon\varepsilon}_{\nu,\sigma}(E_{\nu,f},0)
=\frac{\sqrt{2\pi}}{\sigma}|J_{\nu,f}|^2.
\label{eq:dsf-pole-height}
\end{equation}
Its integrated weight is $2\pi|J_{\nu,f}|^2$, so the peak height is proportional to the spectral weight at fixed $\sigma$.

Furthermore, TCSA tests the redistribution of weight between mesons and two-particle states.
The finite-volume Hamiltonian in the zero-momentum, orthonormal Virasoro basis is~\cite{HorvathHodsagiTakacs2022}
\begin{equation}
\begin{split}
\langle i|H_f(L)|j\rangle
={}&\frac{2\pi}{L}\left(\Delta_i-\frac{1}{24}\right)\delta_{ij}
+2\pi\eta_f|h|^{8/15}\langle i|\varepsilon(1)|j\rangle
-h(2\pi)^{1/8}L^{7/8}\langle i|\sigma(1)|j\rangle.
\end{split}
\label{eq:tcsa-hamiltonian}
\end{equation}
Here $\Delta_i$ is the conformal dimension of $|i\rangle$, and $\varepsilon(1)$ and $\sigma(1)$ are the plane-CFT fields at $z=\bar z=1$.
The cylinder energy operator is $\varepsilon(0)=(2\pi/L)\varepsilon(1)$.
At $L=2\pi$, the cutoff $\Delta_i\leq36.125$ gives $12\,820$ basis states.
Increasing the cutoff from $32.125$ to $36.125$ changes the prominent spectral weights by up to $5\%$ at $\eta_f=-0.18$.
The lowest $40$ eigenstates, including the ground state, give the response
\begin{equation}
D^{\varepsilon\varepsilon}_{L,\sigma}(\omega,0)
=\frac{8\pi^3}{L}\sum_{n=1}^{39}
\left|{}_L\langle n_f|\varepsilon(1)|0_f\rangle_L\right|^2
\frac{\exp[-(\omega-E_{n,f}+E_{0,f})^2/(2\sigma^2)]}
{\sqrt{2\pi}\sigma}.
\label{eq:tcsa-dsf}
\end{equation}
The two-particle states contribute discrete lines above $2m_{1,f}$, where $m_{1,f}$ is the first excitation gap.

\section{Meson decay near the two-particle threshold}
\label{sec:spectral-transfer}

\begin{figure}[!htbp]
\centering
\includegraphics[width=0.8\linewidth]{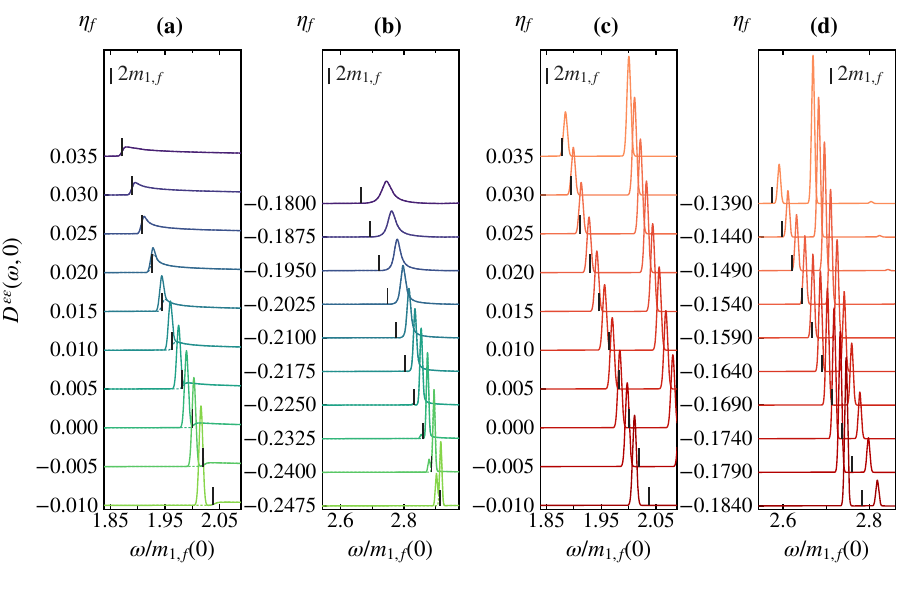}
\caption{Energy-density response $D^{\varepsilon\varepsilon}(\omega,0)$ near the third-meson [(a,c)] and fourth-meson [(b,d)] thresholds.
Panels (a,b) show the form-factor results and (c,d) show the TCSA results at $L=2\pi$.
Each panel contains ten equally spaced values of $\eta_f$, decreasing from top to bottom, with vertical offsets between successive curves.
Solid curves give the total response, and dashed curves in (a,b) give its continuum contribution.
Black vertical marks indicate $2m_{1,f}$.
The Gaussian width is $\sigma=0.015$ at $h=1$, and frequencies are divided by $m_{1,f}(0)$.
The intensity scale and vertical offsets are shared by (a,c) and by (b,d).
The continuum resonance that survives after the fourth-meson pole disappears is the central feature of (b,d).}
\label{fig:2}
\end{figure}

The third meson loses its binding and merges into the two-particle continuum as $\eta_f$ increases from the $E_8$ point [Fig.~\ref{fig:2}(a)].
Its integrated weight falls from $16.36$ at $\eta_f=0$ to $1.818$ at $\eta_f=0.020$.
The binding energy there is $4.0\times10^{-4}$, below $\sigma$, thus the bound-state peak can
not be resolved from the continuum.
The bound-state pole then reaches the threshold and merges into the continuum at $\eta_f\simeq0.02181$.

The fourth meson approaches the threshold while a resonance persists in the continuum [Fig.~\ref{fig:2}(b)].
At $\eta_f=-0.2475$, its bound-state pole carries an integrated weight of $4.375$.
As $\eta_f$ increases to $-0.2025$, the pole weight falls to $2.787\times10^{-4}$ and the binding energy to $1.394\times10^{-4}$, while the resonance dominates the response.
The bound-state pole then disappears at $\eta_f\simeq-0.19964$, while the continuum resonance survives.

Furthermore, the TCSA spectra show the same loss of meson weight and growth of neighboring two-particle contributions [Figs.~\ref{fig:2}(c) and \ref{fig:2}(d)].
The third excitation crosses $2m_{1,f}$ at $\eta_f\simeq0.02174$, and its integrated weight decreases from $19.10$ to $9.406$ as $\eta_f$ increases from $-0.010$ to $0.035$.
Similarly, the fourth excitation crosses the threshold at $\eta_f\simeq-0.16150$.
As $\eta_f$ increases from $-0.184$ to $-0.139$, its weight falls from $19.95$ to $5.279$, while that of the next two-particle level grows from $3.469$ to $19.94$.

\section{Conclusion}
In this work, we study the decay of $E_8$ particles and the merging of mesons into the two-particle continuum.
The thermal perturbation couples single particles to the two-particle continuum and gives the fourth particle a decay width above threshold.
The third and fourth mesons approach their corresponding thresholds with quadratically vanishing binding energies and decreasing spectral weights.
The third meson merges into the continuum at its threshold, while a continuum resonance survives the disappearance of the fourth-meson pole.
Furthermore, TCSA reproduces the corresponding loss of meson weight and growth of neighboring two-particle contributions.
A quantitative comparison with BCVO would require incorporating interchain coupling, which we leave for future work.
The predicted transfer of spectral weight from the meson poles to the neighboring two-particle continuum provides a spectral signature that can be tested by inelastic neutron scattering and terahertz spectroscopy on BCVO.


\begin{acknowledgments}
J.W. is supported by the National Natural Science Foundation of China Nos. 12274288, 12450004, the Innovation Program for Quantum Science and Technology Grant No. 2021ZD0301900, and the Fundamental Research Funds for the Central Universities.
J.W. acknowledges the hospitality of Wilczek Quantum Center at Shanghai Institute for Advanced Studies of University of Science and Technology of China.
Xiao Wang is supported by the U.S. Department of Energy under Award Number DE-SC0023905.
\end{acknowledgments}

\section*{Conflict of interest}
The authors declare no competing interests.


\section*{Author contributions}
J.W. conveys the project, X. W. carries out the calculation. X. W. and J. W. analyze the results and write the paper.

\section*{Data availability statement}
The data that support the findings of this study are available from the corresponding author upon reasonable request.


\bibliography{main}

\clearpage
\end{CJK*}
\end{document}